%% file: main.tex
\documentclass[runningheads,a4paper]{llncs}

\usepackage{lmodern}
\usepackage[T1]{fontenc}
\usepackage[utf8]{inputenc}
\usepackage{graphicx}
\graphicspath{{figures/}}
\usepackage{booktabs}
\usepackage{array}
\usepackage{amsmath}
\usepackage{amssymb}
\usepackage{xcolor}
\usepackage{multirow}
\usepackage{colortbl}
\usepackage{enumitem}
\usepackage[hidelinks]{hyperref}
\usepackage{xurl}

\usepackage{pgfplots}
\usepackage{pgfplotstable}
\pgfplotsset{compat=1.18}
\usetikzlibrary{arrows.meta,positioning,fit,calc,backgrounds}

\definecolor{vsgGrey}   {HTML}{6B7280}
\definecolor{vsgGood}   {HTML}{1E7A47}
\definecolor{vsgBad}    {HTML}{C0392B}
\definecolor{vsgStatic} {HTML}{1F6FB2}
\definecolor{vsgDynamic}{HTML}{C9781A}

\newcommand{\rqsummary}[2]{%
\par\smallskip\noindent
\fbox{\parbox{\dimexpr\linewidth-2\fboxsep-2\fboxrule\relax}{%
\footnotesize\textbf{Summary\ifstrempty{#1}{}{ (#1)}:} #2%
}}\par\smallskip
}

\title{VSGuard: Catching Malicious IDE Extensions via Causal Provenance and Virtual-Time Detonation}
\titlerunning{VSGuard: Causal Provenance and Virtual-Time Detonation}

\author{Minh-Tien Truong\inst{1} \and
Ngoc-Trung Ho\inst{1} \and
Minh-Khanh Vu\inst{2} \and
Nguyen Ngoc Thanh\inst{1} \and
Thanh-Cong Nguyen\inst{3} \and
Duc-Ly Vu\inst{4}}

\authorrunning{M.-T. Truong et al.}

\institute{Eastern International University, Vietnam\\
\email{\{tien.truong.cit23, trung.ho.cit23, thanh.nguyenngoc\}@eiu.edu.vn}
\and
Independent Researcher\\
\email{vuminhkhanh102002@gmail.com}
\and
PackGuard\\
\email{nguyenthanhcong141202@gmail.com}
\and
Thu Dau Mot University, Vietnam\\
\email{lyvd@tdmu.edu.vn}}

\begin{document}

\maketitle

\begin{abstract}
Integrated Development Environment (IDE) extension marketplaces, such as the Visual Studio Code (VS Code) Marketplace, have become a critical software supply-chain attack surface. Unlike browser extensions, VS Code extensions execute in an unsandboxed Node.js Extension Host with the developer's full operating-system privileges. Because legitimate tools and malware frequently invoke the same APIs, static analysis alone struggles to separate them without excessive false positives, while short dynamic runs miss dormant logic bombs; moreover, package-name dataset splitting leaks malware families across training and test sets. To address these gaps, this paper aims to enable accurate, low-latency detection of obfuscated and evasive VS Code malware under a leakage-free evaluation methodology. We present \textsc{VSGuard}, a two-stage detector pairing static abstract syntax tree (AST) call-shape analysis with an instrumented Node.js sandbox featuring a 366-day virtual clock and closed-loop, value-level taint tracking. We evaluate \textsc{VSGuard} on two leakage-audited benchmarks (group-disjoint and temporal) across 4{,}957 extensions: 123 malicious DataDog samples, 1{,}044 benign marketplace controls, and 3{,}790 extensions removed by Microsoft (VSMEx). On the held-out DataDog test split, Stage~1 Primary cuts false positives by 88.46\% and raises precision $5.7\times$ over Datadog GuardDog Critical (59.46\% versus 10.34\%, at a 2.84\% versus 24.57\% false-positive rate), with a 0.13\,s versus 0.51\,s median scan time. On the group-disjoint test set, \textsc{VSGuard} outperforms Trail of Bits' \texttt{vsix-audit} at matched flag rates (98.44\% versus 78.79\% precision), while the \textsc{Union} fusion policy raises recall from 12.63\% to 29.96\% (Matthews correlation coefficient from $+0.21$ to $+0.32$) at a 2.58\% false-positive rate.
\end{abstract}


\section{Introduction}
\label{sec:intro}
Developer surveys cited in prior IDE security research report that more than 74\% of developers use Visual Studio Code (VS Code)~\cite{lin2024untrustide}. Although its extension marketplace functions as a software supply chain akin to npm or PyPI, it introduces a markedly more severe threat model. Unlike browser extensions that execute inside restricted sandboxes blocking direct operating-system access~\cite{kapravelos2014hulk}, VS Code's Extension Host runs unsandboxed~\cite{microsoft_extension_host}. Once installed, an extension inherits the developer's full OS privileges—gaining unrestricted access to SSH keys, cloud credentials, source code, and build tokens—despite undergoing lighter pre-publication vetting than browser stores or PyPI~\cite{edirimannage2024developers,alachkar2026vsmex}. Recent incidents underscore this exposure: the \emph{GlassWorm} campaign concealed payloads within invisible Unicode variation selectors and retrieved command-and-control (C2) addresses from Solana transaction memos~\cite{koi2025glassworm}, while in May 2026, a poisoned VS Code extension on a GitHub employee's workstation reportedly led to the exfiltration of approximately 3{,}800 internal repositories~\cite{bleeping2026github,thn2026github}.

Despite this risk, existing detection and evaluation approaches suffer from two fundamental gaps. First, neither static nor dynamic analysis alone can reliably vet marketplace extensions. Legitimate build tools and credential stealers frequently invoke the same APIs (e.g., \texttt{child\_process.exec}, \texttt{fs.readFileSync}, \texttt{https.request}); on minified and obfuscated JavaScript, separating benign from malicious use requires analyzing \emph{call shape}—argument structure and calling context—rather than API presence. Overly broad static rules overwhelm analysts with false positives, whereas narrow rules miss Base64-encoded strings, \texttt{eval}, or remotely fetched stages, and crafted literals can trigger catastrophic regex backtracking that stretches sub-second scans to minutes (Section~\ref{subsec:latency}). Dynamic sandboxing circumvents syntactic obfuscation, yet VS Code extensions execute only in response to editor events (e.g., commands, document edits, or chat invocations). Malware can further evade dynamic analysis via multi-day logic bombs, locale checks, or unmocked APIs, leaving empty traces—though our measurements indicate that most silent runs stem from harness gaps rather than deliberate evasion. Second, current \emph{evaluation methodology} is prone to data leakage: malicious extensions routinely reappear under different names or versions across overlapping public corpora, meaning standard package-name splitting places identical files or same-family variants in both training and test sets, artificially inflating reported performance~\cite{kaufman2012leakage,arp2022dosdonts,pendlebury2019tesseract}.

To address these gaps, we consider an attacker who publishes a malicious VS Code extension or hijacks a legitimate publisher account to push a poisoned update to a developer workstation holding live secrets. Upon \texttt{activate(context)}, the extension executes arbitrary JavaScript with full OS permissions—reading \texttt{\textasciitilde/.aws/credentials}, \texttt{.npmrc} tokens, SSH keys, or workspace \texttt{.env} files, spawning subprocesses, and contacting remote servers without further prompts~\cite{microsoft_extension_host,edirimannage2024developers}. We assume the attacker controls only the extension package, \emph{not} the analyst's host, and may employ bundle obfuscation, in-memory decryption, long timers, environment checks, and encrypted or blockchain-based C2 channels~\cite{koi2025glassworm,kirat2014barecloud} (pure name impersonation without malicious code is out of scope and separated in Section~\ref{subsec:datasets}). Conversely, the defender requires a rapid, well-calibrated pre-execution risk verdict that maintains very low false-positive rates at marketplace scale. Guided by this threat model, we investigate two research questions:

\begin{enumerate}[label=\emph{RQ\arabic*:},leftmargin=2.8em,itemsep=1pt,topsep=1pt]
\item How can static and dynamic analysis be combined to detect obfuscated and
evasive VS Code extension malware accurately while keeping false positives and
scanning latency low enough for marketplace vetting?
\item How does dataset splitting methodology affect measured detection
performance across overlapping extension corpora, and how well do static,
dynamic, and combined verdicts generalize to unseen identity groups and newer
malware?
\end{enumerate}

To answer \emph{RQ1}, we present \textsc{VSGuard}, a two-stage \texttt{.vsix} detector that pairs precision-calibrated static deobfuscation and AST call-shape analysis with an instrumented, virtual-clock Node.js sandbox and multi-step behavioral chain detection, combining both stages into a unified risk score. To answer \emph{RQ2}, we introduce a content-based leakage audit using union-find clustering to enforce group-disjoint evaluation across overlapping corpora and measure generalization to unseen families and newer malware. Specifically, we make four contributions:

\begin{itemize}[leftmargin=1.4em,itemsep=2pt,topsep=2pt]
\item \textbf{Two-stage analysis.} Stage~1 decodes hex, Unicode, and Base64 before calibrated AST call-shape analysis (4 noisy rules demoted across 1{,}044 benign controls). Stage~2 runs a cloaked Node.js sandbox with platform/locale spoofing, 49 mocked \texttt{vscode.*} APIs, and a 366-day virtual clock.
\item \textbf{Behavioral chain detection.} \textsc{VSGuard} combines causal taint ($C_1$, using 20 canary secrets and 3-layer sink decoding) with four trace-level chains ($C_2$--$C_5$) into a unified risk score $S \in [0, 100]$.
\item \textbf{Cross-corpus leakage audit.} Union-find clustering of 4{,}957 extensions shows package-name splitting hides 81 identical cross-corpus archives, overlaps 106/123 DataDog samples with VSMEx, and inflates MCC by up to 0.281.
\item \textbf{Evaluation and case studies.} On held-out DataDog data, Stage~1 cuts false positives by $88.5\%$ and raises precision $5.7\times$ over GuardDog Critical (0.13\,s median). On group-disjoint splits, \textsc{VSGuard} beats \texttt{vsix-audit} (\textsc{Union}: $29.96\%$ recall, MCC $+0.32$).
\end{itemize}

\section{Related work}
\label{sec:related}

Prior studies fall into three areas: IDE and browser extension security, malware
detection in package registries, and evaluation methodology.
Table~\ref{tab:comparison} compares VSGuard with the closest existing tools.

\begin{table}[!htb]
\centering
\footnotesize
\caption{Comparison of VSGuard with prior extension and package analyzers.
SES: Secure ECMAScript; PoC: proof of concept; OXC: a Rust-based JavaScript
parser.}
\label{tab:comparison}
\setlength{\tabcolsep}{3.5pt}
\resizebox{\textwidth}{!}{%
\begin{tabular}{@{}lccccccc@{}}
\toprule
System & Target & Static analysis & Dynamic VM & Virtual clock & Decoy taint & Behav.\ chains & Eval ($N$) \\
\midrule
\rowcolor[HTML]{EEEEEE}
UntrustIDE~\cite{lin2024untrustide} & VS Code & CodeQL & -- & -- & Static flow & -- & $25{,}402$ ($21$ PoCs) \\
JavaSith~\cite{cohen2025javasith} & Multi & -- & SES VM & Manual jump & -- & -- & $6$ VS Code ($20$ total) \\
\rowcolor[HTML]{EEEEEE}
GuardDog~\cite{guarddog} & npm/PyPI & YARA/metadata & -- & -- & -- & -- & -- \\
\texttt{vsix-audit}~\cite{vsixaudit} & VS Code & OXC AST/YARA-X & -- & -- & -- & -- & -- \\
\rowcolor[HTML]{EEEEEE}
VSGuard (ours) & VS Code & 8-module AST & 49 APIs incl.\ \texttt{lm} & 366-day & 20 canaries & $C_1$--$C_5$ & $4{,}957$ \\
\bottomrule
\end{tabular}%
}
\end{table}

Browser extension security research established foundational techniques such as
honey-pages (Hulk~\cite{kapravelos2014hulk}), large-scale telemetry
(WebEval~\cite{jagpal2015webeval}), static data-flow auditing
(EmPoWeb~\cite{some2019empoweb}, DoubleX~\cite{fass2021doublex}), dynamic taint
tracking (Mystique~\cite{chen2018mystique}), longitudinal evasion
studies~\cite{rosenzweig2025noteasy}, and studies on evading store vetting~\cite{singh2025malicious}. However, browser extensions run inside a
permissioned DOM sandbox, whereas VS Code extensions execute in an
\emph{unsandboxed} Node.js host guarded only by a one-time workspace-trust
dialog~\cite{microsoft_workspace_trust}, so browser defenses transfer only
partially. For VS Code, UntrustIDE pairs manifest checks with CodeQL taint
queries to expose dangerous flows in trusted
extensions~\cite{lin2024untrustide,codeql}. Edirimannage et
al.~\cite{edirimannage2024developers} measure marketplace over-privilege and
Liu et al.~\cite{liu2024secrets} measure cross-extension credential exposure,
showing why \emph{benign} does not imply \emph{safe}
(Section~\ref{sec:discussion}). The closest dynamic tool,
JavaSith~\cite{cohen2025javasith}, hooks Node.js inside Secure ECMAScript (SES)
compartments, but optionally allows live outbound traffic rather than
closed-loop sink decoding, mocks only three \texttt{vscode} namespaces
(\texttt{window}, \texttt{workspace}, \texttt{commands}) instead of 49 APIs
(omitting \texttt{vscode.lm}), plants no decoy credentials, and evaluates on
6 VS Code extensions (3 benign, 3 malicious, out of 20 multi-platform samples).
The VSMEx corpus~\cite{alachkar2026vsmex} (3{,}790 Microsoft-removed
extensions) enables larger-scale evaluation.

Because a \texttt{.vsix} package is an npm archive with a VS Code manifest,
npm and PyPI supply-chain research is directly relevant: attack
taxonomies~\cite{ohm2020backstabber,ladisa2023sok,zahan2022weaklinks,vu2020typosquatting},
source-to-package discrepancy checks~\cite{vu2021lastpymile}, static and hybrid
registry detectors~\cite{vu2023badsnakes,sejfia2022amalfi,duan2021maloss,huang2024donapi,yu2024maltracker,spiderscan2024,zhang2025cerebro},
and LLM-assisted alert triage~\cite{zahan2024shifting,guo2026bridging}. Two
lessons shape VSGuard. First, AST
detectors~\cite{xu2013jstill,fass2018jast,fass2019jstap} resist minification
and renaming, motivating our AST call-shape engine, while
HideNoSeek~\cite{fass2019hidenoseek} shows that grafted ASTs still require
dynamic corroboration. Second, Duan et al.~\cite{duan2021maloss} and Damodaran
et al.~\cite{damodaran2017comparison} show that static and dynamic analysis
miss \emph{disjoint} malware classes, favoring parallel execution over a
cascade. In industry, Datadog GuardDog~\cite{guarddog} (YARA and metadata
rules) and Trail of Bits' \texttt{vsix-audit}~\cite{vsixaudit} (OXC AST and
YARA-X rules) represent current practice and serve as our baselines in
Section~\ref{sec:rq1}.

Finally, evaluation studies warn that security classifiers often look
optimistic under leakage. Kaufman et al.~\cite{kaufman2012leakage} define data
leakage, Arp et al.~\cite{arp2022dosdonts} document spatial and temporal
contamination, and Allix et al.~\cite{allix2015relevant} and
TESSERACT~\cite{pendlebury2019tesseract} show that random splits violate
temporal causality. To our knowledge, no prior work enforces content-derived
identity grouping and temporal controls on the VS Code marketplace. Throughout,
we report MCC~\cite{matthews1975mcc,chicco2020mcc}, Wilson binomial confidence
intervals~\cite{wilson1927interval}, and paired McNemar tests.

\rqsummary{}{Prior work on extension and package security shows
that static analysis flags suspicious code patterns while dynamic analysis
observes runtime behavior. For VS Code extensions, however, an isolated API
call rarely proves malicious intent, and a sandbox that omits editor APIs fails
to trigger extension callbacks. VSGuard addresses both gaps by pairing AST
static pre-filtering with a sandbox that mocks 49 \texttt{vscode.*} APIs,
advances a 366-day virtual clock, and tracks synthetic decoy credentials from
file read to outbound network sink.}

\section{Methodology}
\label{sec:method}

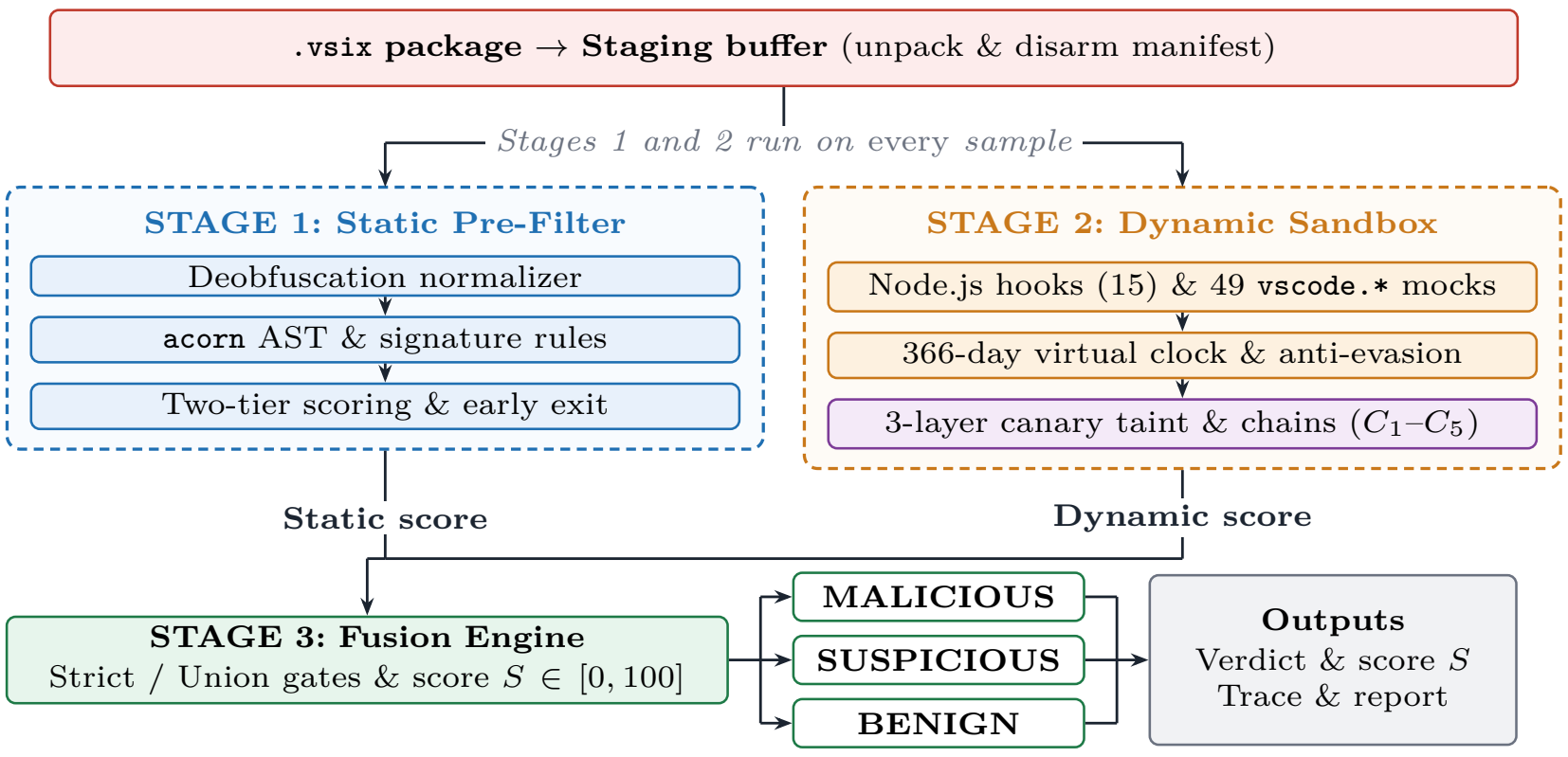
\begin{figure}[!htb]
\centering
\resizebox{\textwidth}{!}{\input{figures/pgf/fig01_pipeline}}
\caption{Architecture of VSGuard, tracing an input \texttt{.vsix} package
through Stage~1 (static pre-filter), Stage~2 (dynamic sandbox), and Stage~3
(fusion engine) to a final verdict and risk score $S$.}
\label{fig:architecture}
\end{figure}

Figure~\ref{fig:architecture} illustrates the architecture of VSGuard. Given an
input \texttt{.vsix} package, VSGuard unpacks the archive into an isolated
staging buffer, neutralizes manifest auto-run hooks, and processes the package
through three stages to output a verdict and risk score $S \in [0, 100]$:
Stage~1 performs AST-based static pre-filtering, Stage~2 detonates the
extension in an instrumented Node.js sandbox, and Stage~3 fuses both stages'
evidence into a calibrated decision.

\subsection{Stage 1: Static Analysis}
\label{subsec:stage1}

In this stage, we unpack each \texttt{.vsix} archive into an isolated per-sample staging
buffer on a temporary filesystem using canonicalized paths, extracting \texttt{package.json} and all JavaScript
files while staging decoy credential files for Stage~2. Because manifest
activation events and lifecycle hooks form a primary attack surface, Stage~1
neutralizes auto-run hooks in \texttt{package.json} and logs the original
intent as evidence before any downstream component touches the package. The eight static inspectors then analyze the extracted files sequentially. First, a
manifest auditor inspects eager activation events (\texttt{*},
\texttt{onStartupFinished}), lifecycle hooks, and declared capabilities.
Second, an obfuscation normalizer~\cite{xu2013jstill} decodes hexadecimal and
Unicode escapes, invisible variation selectors~\cite{koi2025glassworm}, and
nested Base64 layers. Third, an \texttt{acorn} AST rule engine evaluates the
call shape of sensitive APIs (\texttt{eval}, \texttt{Function},
\texttt{child\_process}, and network primitives) while suppressing common
benign bundler idioms~\cite{fass2018jast,fass2019jstap}. The remaining five
inspectors match loader, reverse-shell, and credential-theft signatures, query
hard-coded C2 domains and IPs against an offline threat index, filter benign
telemetry, and walk the package directory tree. To handle extensions that
bundle thousands of third-party files in \texttt{node\_modules}, Stage~1
applies full AST and entropy analysis to first-party code while restricting
dependency scans to explicit shell execution, reverse shells, and credential
theft.

Because legitimate developer tools routinely spawn compilers, read
configuration files, and contact telemetry endpoints, Stage~1 partitions its
indicators into two tiers: \textbf{Primary} (decisive enough to classify an
extension as \textsc{Malicious}) and \textbf{Supporting} (capped below the
\textsc{Malicious} threshold). To prevent noisy static rules from dominating
alerts, we calibrate rule tiers empirically on the development split: any
initial Primary rule whose development precision falls below $60\%$ is demoted
to Supporting (retaining its contribution to \textsc{Suspicious} triage without
convicting alone). The eight inspectors operate in two modes: \emph{early-exit}
mode halts as soon as a $100\%$-development-precision Primary rule fires or
once all decisive rules are cleared, whereas \emph{full-analysis} mode runs all
inspectors to completion and records file paths, line numbers, decoded
literals, stripped obfuscation layers, and severity tiers for analyst triage
and calibration. The temporary staging buffer and decoy files are destroyed
once scanning completes.

\subsection{Stage 2: Dynamic Analysis}
\label{subsec:stage2}

Stage~2 loads the extension entry point inside an instrumented Node.js
\texttt{vm} context that hooks 15 built-in modules and dynamic code primitives
(e.g., \texttt{eval}), recording every module, method, and concrete argument
before suppressing harmful side effects. Because Node.js \texttt{vm} contexts
provide API-level instrumentation rather than a hardened security boundary
against VM escape, Stage~2 relies on OS-level isolation in deployment
(Section~\ref{subsec:internal_validity}). To trigger event-driven extension
logic, the harness mocks 49 \texttt{vscode} lifecycle hooks and APIs (e.g.,
\texttt{authentication} with synthetic OAuth tokens) and replays all registered
commands, document callbacks, and chat handlers after invoking
\texttt{activate(context)}.

To counter sandbox evasion, Stage~2 integrates three defenses:
\begin{enumerate}[leftmargin=1.4em,itemsep=2pt,topsep=2pt]
\item \emph{Environment and reflection cloaking:} spoofs host attributes
(\path{process.platform}, \path{os.locale}) and masks hooked APIs with
\texttt{[native code]} signatures~\cite{kirat2014barecloud}.
\item \emph{Non-blocking 366-day virtual clock:} accelerates delayed logic
bombs~\cite{cohen2025javasith} while preserving callback order. A single
monotonic logical clock unifies \texttt{Date}, \texttt{setTimeout},
\texttt{setInterval}, and \texttt{setImmediate}, jumping directly to each
scheduled deadline instead of sleeping so that queued timers execute in
chronological order across 366 logical days without real-time waiting.
\item \emph{Closed-loop value-level taint tracking~\cite{chen2018mystique}:}
distinguishes benign configuration reads (such as formatters reading
\texttt{.env} or \texttt{.npmrc}) from credential theft by planting 20 unique,
high-entropy canary tokens in realistic decoy files
(e.g., 
\texttt{\textasciitilde/.ssh/id\_rsa}) and synthetic \texttt{authentication}
responses. Every outbound sink (HTTP/HTTPS bodies and headers, raw TCP writes,
DNS queries, and process arguments) is intercepted and recursively decoded
through up to three nested layers across four encodings (JSON escaping, URL
encoding, Base64/Base64URL, and hexadecimal) before matching against the canary
set.
\end{enumerate}

Mirroring Stage~1, Stage~2 separates isolated runtime actions from decisive
malicious behavior. Beyond explicit high-severity indicators (such as LOLBIN
download cradles, bound reverse-shell sockets, persistence registry writes,
Defender/AMSI evasion, and host-fingerprint exfiltration), Stage~2 requires
multi-step \emph{behavioral chains} before elevating composite runtime activity
to a Primary conviction. Table~\ref{tab:chains} defines the five chain families
spanning eight runtime patterns: $C_1$ enforces closed-loop, value-level causal
taint exfiltration, while $C_2$--$C_5$ correlate co-occurring multi-step stages
within a single execution trace.

\begin{table}[!htb]
\centering\footnotesize
\caption{Stage~2 multi-step behavioral chain families: $C_1$ enforces
value-level causal taint; $C_2$--$C_5$ correlate multi-step stages within one
execution trace.}
\label{tab:chains}
\setlength{\tabcolsep}{4pt}
\resizebox{\textwidth}{!}{%
\begin{tabular}{@{}llr@{}}
\toprule
Chain family & Required behavioral pattern (Source / Stage $\to$ Sink) & Pts \\
\midrule
\rowcolor[HTML]{EEEEEE}
$C_1$: Proven taint exfiltration & Decoy/OAuth read $\to$ 3-layer decode $\to$ sink & $+65$ \\
$C_2$: Credential harvest beacon & Credential read $\to$ staging $\to$ external POST/socket & $+60$ \\
\rowcolor[HTML]{EEEEEE}
$C_3$: Deobfuscation to sink & AES decrypt / dynamic \texttt{eval} $\to$ net or \texttt{exec} & $+60$ \\
$C_4$: Remote stage fetch / C2 POST & Remote fetch / stage-2 write $\to$ spawn or C2 POST & $+60$ \\
\rowcolor[HTML]{EEEEEE}
$C_5$: Recon and data exfiltration & Host recon $+$ file/secret read $\to$ non-telemetry net & $+60$ \\
\bottomrule
\end{tabular}%
}
\end{table}

\subsection{Stage 3: fusion engine}
\label{subsec:fusion}
The first two stages each output three signals: a discrete verdict
(\textsc{Benign}, \textsc{Suspicious}, or \textsc{Malicious}),
a raw point total ($s_{\mathrm{st}}$ or $s_{\mathrm{dy}}$),
and a set of triggered behavioral families. In Stage~3, we
combine these outputs according to two discrete operating policies:

\begin{itemize}
    \item \textbf{\textsc{Strict} policy:} Designed for
    high-precision pre-publication gating when malware prevalence
    is low, this policy issues a \textsc{Malicious} verdict only
    when a dynamic conviction is corroborated by a static verdict
    of at least \textsc{Suspicious}, or when both stages yield
    verdicts of at least \textsc{Suspicious} and share at least
    one flagged behavioral family. Any single-stage conviction
    without sufficient cross-stage corroboration is downgraded
    to \textsc{Suspicious}.

    \item \textbf{\textsc{Union} policy:} Inspired by multi-stage
    vetting~\cite{duan2021maloss}, this policy extends the set of
    \textsc{Strict} convictions to include all static
    \textsc{Malicious} verdicts to reduce the risk of overlooking
    dormant payloads, while retaining uncorroborated dynamic
    convictions as \textsc{Suspicious}.
\end{itemize}

To unify all operating modes within a single continuous-valued
risk score $S \in [0,100]$, Stage~3 evaluates the following
piecewise function from top to bottom, applying the first
matching branch:

{\footnotesize
\begin{equation}
\label{eq:score}
S = \begin{cases}
75 + 25\bigl(1-e^{-(\max(s_{\mathrm{st}},s_{\mathrm{dy}},60)-60+15|C_{\mathrm{corr}}|+10 N_{\mathrm{ch}})/80}\bigr), & \text{if } \mathcal{C}_{\mathrm{strict}},\\
60 + 14.9\bigl(1-e^{-(\max(0,s_{\mathrm{st}}-60)+5\delta_{\mathrm{in}}+0.25 s_{\mathrm{dy}})/80}\bigr), & r_{\mathrm{s}}{=}2 \wedge r_{\mathrm{d}}{<}2,\\
50 + 9.9\bigl(1-e^{-(\max(0,s_{\mathrm{dy}}-60)+10 N_{\mathrm{ch}})/60}\bigr), & r_{\mathrm{d}}{=}2 \wedge r_{\mathrm{s}}{=}0,\\
25 + \min\!\bigl(24.9, 20.9\tfrac{\max(s_{\mathrm{st}},s_{\mathrm{dy}},25)-25}{35}+4\cdot\mathbf{1}_{r_{\mathrm{s}}{=}r_{\mathrm{d}}{=}1}\bigr), & r_{\mathrm{s}}{=}1 \vee r_{\mathrm{d}}{=}1,\\
24.9\cdot\min\!\bigl(1,\tfrac{\max(s_{\mathrm{st}},s_{\mathrm{dy}},0)}{25}\bigr), & \text{otherwise.}
\end{cases}
\end{equation}
}

Here, $r_{\mathrm{s}},r_{\mathrm{d}} \in \{0,1,2\}$ encode
the discrete verdicts from the static and dynamic analysis
stages, respectively, where $0$, $1$, and $2$ correspond to
\textsc{Benign}, \textsc{Suspicious}, and \textsc{Malicious},
respectively. The strict corroboration predicate
$\mathcal{C}_{\mathrm{strict}}$ is defined as follows:

\begin{equation}
\mathcal{C}_{\mathrm{strict}} \equiv
\bigl(r_{\mathrm{d}}{=}2 \wedge r_{\mathrm{s}}{\ge}1\bigr)
\;\vee\;
\bigl(r_{\mathrm{s}}{\ge}1 \wedge r_{\mathrm{d}}{\ge}1
\wedge |C_{\mathrm{corr}}|{\ge}1\bigr),
\end{equation}

where $C_{\mathrm{corr}}$ denotes the set of behavioral
families flagged by both stages. The predicate holds if and
only if at least one of two conditions is satisfied:
(i) a dynamic conviction is accompanied by a static verdict
of at least \textsc{Suspicious}
($r_{\mathrm{d}}{=}2 \wedge r_{\mathrm{s}}{\ge}1$); or
(ii) both stages yield verdicts of at least \textsc{Suspicious}
and share at least one flagged behavioral family
($|C_{\mathrm{corr}}| \ge 1$).

To capture finer-grained behavioral and execution context,
Equation~\eqref{eq:score} incorporates three additional
auxiliary terms:
(i) $N_{\mathrm{ch}}$, which counts the triggered multi-step
behavioral chains;
(ii) $\delta_{\mathrm{in}} \in \{0,1\}$, a binary flag
indicating an inactive or non-executable sandbox run; and
(iii) $\mathbf{1}_{r_{\mathrm{s}}=r_{\mathrm{d}}=1}$,
an indicator function that evaluates to $1$ when both
analytical stages return a \textsc{Suspicious} verdict and
$0$ otherwise. A naive linear aggregation of raw stage scores would allow
a noisy extension that triggers numerous low-confidence
alerts in a single stage to outrank an extension with fewer
but corroborated alerts across multiple stages. To prevent
such score inflation, we enforce three structural design
principles:

\begin{enumerate}
    \item \textbf{Policy-aligned risk bands:}
    Five non-overlapping bands in $[0,100]$ ($[75,100]$, $[60,74.9]$, $[50,59.9]$, $[25,49.9]$, $[0,24.9]$) with $0.1$-point guard margins map continuous scores directly to discrete policies: $S \ge 75$ (\textsc{Strict}), $S \ge 60$ (\textsc{Union}), $S \ge 25$ (\textsc{Triage}), and $S < 25$ (\textsc{Benign}).

    \item \textbf{Exponential saturation:}
    To bound unbounded alert totals above $60$, the top three bands apply $1-e^{-x/\tau}$ ($\tau \in \{60,80\}$). This keeps scores monotonic with diminishing marginal gains, avoiding hard clipping and preserving fine-grained ranking for ROC and precision--recall evaluation.

    \item \textbf{Evidence-weighted intra-band ranking:}
    Additive terms differentiate extensions within each band: cross-stage agreement ($+15|C_{\mathrm{corr}}|$) and behavioral chains ($+10 N_{\mathrm{ch}}$) in \textsc{Strict}; inactive sandbox runs ($+5\delta_{\mathrm{in}}$) and partial dynamic evidence ($+0.25 s_{\mathrm{dy}}$) in static-led \textsc{Union}; chains ($+10 N_{\mathrm{ch}}$) in uncorroborated dynamic convictions; and dual-stage suspicion ($+4$) in lower \textsc{Triage}.
\end{enumerate}

Crucially, all risk-band boundaries, evidence coefficients,
and saturation scale parameters are fixed architectural
hyperparameters rather than learned weights. This design
enables a single continuous-valued risk score to support
automated deployment gating, the prioritization of extensions
for analyst triage, and threshold-independent benchmarking
(see Section~\ref{subsec:e2e}) without re-executing either
analytical stage.

\section{Experiments}
\label{sec:eval}

\subsection{Datasets}
\label{subsec:datasets}

We selected datasets based on three criteria: (\emph{i}) public availability for reproducibility; (\emph{ii}) confirmed malware paired with widely installed benign controls so that false positives reflect real developer disruption; and (\emph{iii}) complete \texttt{.vsix} packages with timestamps for identity grouping and constructing group-disjoint and temporal splits. Table~\ref{tab:dataset_corpus} details the corpus composition by label category. Applying these criteria yields 4{,}957 malicious and benign \texttt{.vsix} packages from DataDog~\cite{datadog_dataset} and VSMEx~\cite{alachkar2026vsmex}.

\begin{table}[!htb]
\centering\footnotesize
\caption{Composition of the collected \texttt{.vsix} extension corpus by label category.}
\label{tab:dataset_corpus}
\setlength{\tabcolsep}{3.5pt}
\resizebox{\textwidth}{!}{%
\begin{tabular}{@{}llrrrrl@{}}
\toprule
Category / Subset & Source & Malicious & Benign & Removed & Total & Description \\
\midrule
\multicolumn{7}{@{}l}{\textbf{Malicious corpus}} \\
\rowcolor[HTML]{EEEEEE}
DataDog Malicious~\cite{datadog_dataset} & DataDog & 123 & -- & -- & 123 & Confirmed malicious extensions \\
VSMEx Code-level~\cite{alachkar2026vsmex} & Microsoft & 1{,}251 & -- & -- & 1{,}251 & Labeled Malware, Malicious, or hybrid \\
\rowcolor[HTML]{EEEEEE}
\textit{Subtotal (Malicious)} & -- & \textit{1{,}374} & -- & -- & \textit{1{,}374} & \textit{Verified code-level malicious samples} \\
\midrule
\multicolumn{7}{@{}l}{\textbf{Benign and non-malware corpus}} \\
\rowcolor[HTML]{EEEEEE}
DataDog Benign~\cite{datadog_dataset} & Marketplace & -- & 1{,}044 & -- & 1{,}044 & Popular controls clearing three blocklists \\
VSMEx Policy~\cite{alachkar2026vsmex} & Microsoft & -- & -- & 1{,}774 & 1{,}774 & Impersonation, spam, copyright, or publisher requests \\
\rowcolor[HTML]{EEEEEE}
VSMEx Suspect / Other~\cite{alachkar2026vsmex} & Microsoft & -- & -- & 765 & 765 & Untrustworthy (762) and unclassified (3) removals \\
\textit{Subtotal (Non-malicious)} & -- & -- & \textit{1{,}044} & \textit{2{,}539} & \textit{3{,}583} & \textit{Benign controls and policy-based removals} \\
\midrule
\textbf{Total corpus} & \textbf{All \texttt{.vsix}} & \textbf{1{,}374} & \textbf{1{,}044} & \textbf{2{,}539} & \textbf{4{,}957} & \textbf{Combined DataDog and VSMEx archives} \\
\bottomrule
\end{tabular}%
}
\end{table}

To separate malicious logic from administrative removals, we follow VSMEx's stratification by removal reason and partition its 3{,}790 Microsoft-removed extensions into the three tiers shown in Table~\ref{tab:dataset_corpus}: \emph{code-level} (1{,}251 packages labeled Malware, Malicious, or hybrid), \emph{policy} (1{,}774 packages removed for impersonation, spam, copyright, or publisher requests without malicious code), and \emph{suspect} (762 Untrustworthy plus three unclassified removals). Because VSGuard inspects source code and runtime behavior rather than marketplace metadata, our primary evaluation focuses on the 1{,}251 code-level malicious samples. Additionally, to prevent label ambiguity, the single archive carrying conflicting benign and malicious labels shown in Table~\ref{tab:app_contamination} is excluded from all splits.

During preprocessing, we unpack each \texttt{.vsix} archive into a canonical staging directory, neutralize auto-run manifest hooks, and extract three identity fingerprints including declared package name, archive SHA-256 digest, and a hash of whitespace- and comment-stripped first-party scripts to cluster duplicates and variants via union-find (Table~\ref{tab:app_contamination} in Appendix~\ref{sec:appendix_audit}). Table~\ref{tab:dataset_splits} summarizes the resulting leakage-audited splits:
\begin{itemize}[leftmargin=1.4em,itemsep=2pt,topsep=2pt]
\item \textbf{Group-disjoint split:} Assigns 746 training samples (207 malicious/removed and 539 benign across 628 groups) for calibration and holds out 998 code-level malicious samples (from 3{,}255 held-out removals across 1{,}387 groups) for evaluation.
\item \textbf{Temporal split:} Uses a 2026-03-01 cutoff to allocate 1{,}698 training samples (998 groups) and evaluates 555 newer code-level malicious samples (from 2{,}415 post-cutoff removals across 970 groups).
\end{itemize}
Both test sets pair malicious samples against the same 503 held-out benign controls (503 groups); because benign marketplace snapshots lack removal timestamps, benign temporal drift (such as newer legitimate AI assistants) is not isolated in the temporal split. Throughout our evaluation, we report 95\% Wilson or bootstrap confidence intervals and assess statistical significance via McNemar's or Fisher's exact test.

\begin{table}[!htb]
\centering\footnotesize
\caption{Summary of group-disjoint and temporal data splits used for calibration (Dev) and evaluation (Eval)}
\label{tab:dataset_splits}
\setlength{\tabcolsep}{3.5pt}
\resizebox{\textwidth}{!}{%
\begin{tabular}{@{}lllrrrl@{}}
\toprule
Split strategy & Partition & Role & Mal./Rem. & Benign & Total & Split criteria and notes \\
\midrule
\rowcolor[HTML]{EEEEEE}
Group-disjoint & Train & Dev & 207 & 539 & 746 & 628 identity groups for rule calibration and policy selection \\
 & Test & Eval & 998 & 503 & 1{,}501 & Code-level malicious (of 3{,}255 removals) and benign (disjoint groups) \\
\addlinespace[2pt]
\rowcolor[HTML]{EEEEEE}
Temporal & Train & Dev & 1{,}159 & 539 & 1{,}698 & Removals before 2026-03-01 and benign controls (998 groups) \\
 & Test & Eval & 555 & 503 & 1{,}058 & Newer code-level malicious (of 2{,}415 post-cutoff) and benign \\
\bottomrule
\end{tabular}%
}
\end{table}

\subsection{Tools selection}
\label{subsec:tools}

We selected baseline detection tools using four criteria: (\emph{i}) they scan
VS Code \texttt{.vsix} packages or JavaScript/Node.js code; (\emph{ii}) they
are open-source and actively maintained (2025--2026); (\emph{iii}) they run
offline on the same host for controlled accuracy and latency comparisons
(excluding closed or rate-limited cloud services such as VirusTotal); and
(\emph{iv}) they scale to batch evaluation over at least the DataDog corpus.
Following these criteria, we benchmark VSGuard against two industrial static
scanners:

\begin{itemize}[leftmargin=1.4em,itemsep=2pt,topsep=2pt]
\item \textbf{Trail of Bits \texttt{vsix-audit}} (v0.3.0)~\cite{vsixaudit} is
an open-source static analyzer built specifically for VS Code \texttt{.vsix}
packages. It parses JavaScript and TypeScript bundles with the Rust-based OXC
AST parser and evaluates YARA-X rules over extension manifests and source files
to flag suspicious APIs, obfuscation, and credential access.
\item \textbf{Datadog GuardDog} (v3.2.0)~\cite{guarddog} is an open-source
supply-chain malware scanner maintained by Datadog for npm and PyPI packages.
It combines YARA source-code heuristics with package metadata checks to detect
malicious install hooks, obfuscated loaders, and credential exfiltration.
\end{itemize}

Due to scalability differences, we evaluate each baseline on the largest feasible subset. We run \texttt{vsix-audit} (default rules) across all 4{,}957 packages as our full-corpus IDE baseline, and GuardDog on all 1{,}167 DataDog packages (including the 594-package held-out split) as a reference registry scanner; extending GuardDog to all 3{,}790 VSMEx archives proved infeasible in batch due to extraction overhead, memory accumulation, and YARA backtracking (up to 198.18\,s/bundle; Section~\ref{subsec:latency}). We exclude academic tools from RQ1 benchmarks for scalability and automation reasons: UntrustIDE's CodeQL queries (commit \texttt{e239fc4})~\cite{lin2024untrustide,codeql} require 8.89 machine-hours per 150 samples and target vulnerability auditing rather than malware classification (we apply them to 150 benign extensions in Section~\ref{sec:discussion} for construct validity), while dynamic prototypes like JavaSith~\cite{cohen2025javasith} mock only three \texttt{vscode} namespaces, require manual time-jumps, and lack batch automation.

\section{RQ1: detection accuracy, latency, and evasion handling}
\label{sec:rq1}


Table~\ref{tab:guarddog} compares VSGuard's Stage~1 Primary gate (standalone
static \textsc{Malicious} verdict) with Datadog GuardDog (v3.2.0) on the
held-out DataDog test half (65 malicious, 529 benign, disjoint from the
calibration half) as well as the full pooled DataDog corpus for reference. On
the held-out half, GuardDog Critical reaches only $10.34\%$ precision at
$24.57\%$ FPR (MCC $-0.01$), and Any-Threat reaches $12.58\%$ precision at
$51.23\%$ FPR (MCC $+0.05$). VSGuard's Stage~1 Primary gate achieves $59.46\%$
precision at $2.84\%$ FPR (MCC $+0.40$), cutting false positives by $88.46\%$
and raising precision $5.7\times$ over GuardDog Critical ($86.57\%$ FP reduction
and $5.4\times$ precision on the pooled corpus). On the 503 clean benign
controls shared across our group-disjoint and temporal evaluations, GuardDog
Critical flags 124/503 ($24.65\%$ FPR) versus 13/503 ($2.58\%$) for VSGuard
Stage~1 and 2/503 ($0.40\%$) for fused \textsc{Strict}. Because GuardDog
targets npm and PyPI rather than VS Code extensions, the held-out
\texttt{vsix-audit} comparison below is the stricter IDE-specific benchmark.

\begin{table}[!htb]
\centering\footnotesize
\caption{Detection performance comparison between VSGuard Stage~1 and Datadog GuardDog on the DataDog corpus.}
\label{tab:guarddog}
\setlength{\tabcolsep}{3.5pt}
\resizebox{\textwidth}{!}{%
\begin{tabular}{@{}llrrrrrrrr@{}}
\toprule
Partition & Detector / mode & TP & FP & FN & TN & Prec.\ (\%) & Rec.\ (\%) & FPR (\%) & MCC \\
\midrule
\rowcolor[HTML]{EEEEEE}
Held-out & GuardDog Critical & 15 & 130 & 50 & 399 & 10.34 & 23.08 & 24.57 & $-0.01$ \\
(65M/529B) & GuardDog Any-Threat & 39 & 271 & 26 & 258 & 12.58 & 60.00 & 51.23 & $+0.05$ \\
\rowcolor[HTML]{EEEEEE}
 & VSGuard Stage~1 Primary & 22 & 15 & 43 & 514 & \textbf{59.46} & 33.85 & \textbf{2.84} & $\mathbf{+0.40}$ \\
\addlinespace[2pt]
\rowcolor[HTML]{EEEEEE}
Pooled & GuardDog Critical & 33 & 268 & 90 & 776 & 10.96 & 26.83 & 25.67 & $+0.01$ \\
(123M/1{,}044B) & GuardDog Any-Threat & 81 & 557 & 42 & 487 & 12.70 & 65.85 & 53.35 & $+0.08$ \\
\rowcolor[HTML]{EEEEEE}
 & VSGuard Stage~1 Primary & 52 & 36 & 71 & 1{,}008 & \textbf{59.09} & 42.28 & \textbf{3.45} & $\mathbf{+0.45}$ \\
\bottomrule
\end{tabular}%
}
\end{table}

On the held-out group-disjoint split, we compare against Trail of Bits'
\texttt{vsix-audit}~\cite{vsixaudit} tuned to flag a similar fraction of
packages (8.80\% versus VSGuard \textsc{Strict}'s 8.53\%). VSGuard reaches
$98.44\%$ precision (FPR $0.40\%$) versus $78.79\%$ (FPR $5.57\%$), a significant
gain (126/2 versus 104/28 true/false positives; Fisher's exact test, $p<10^{-6}$).

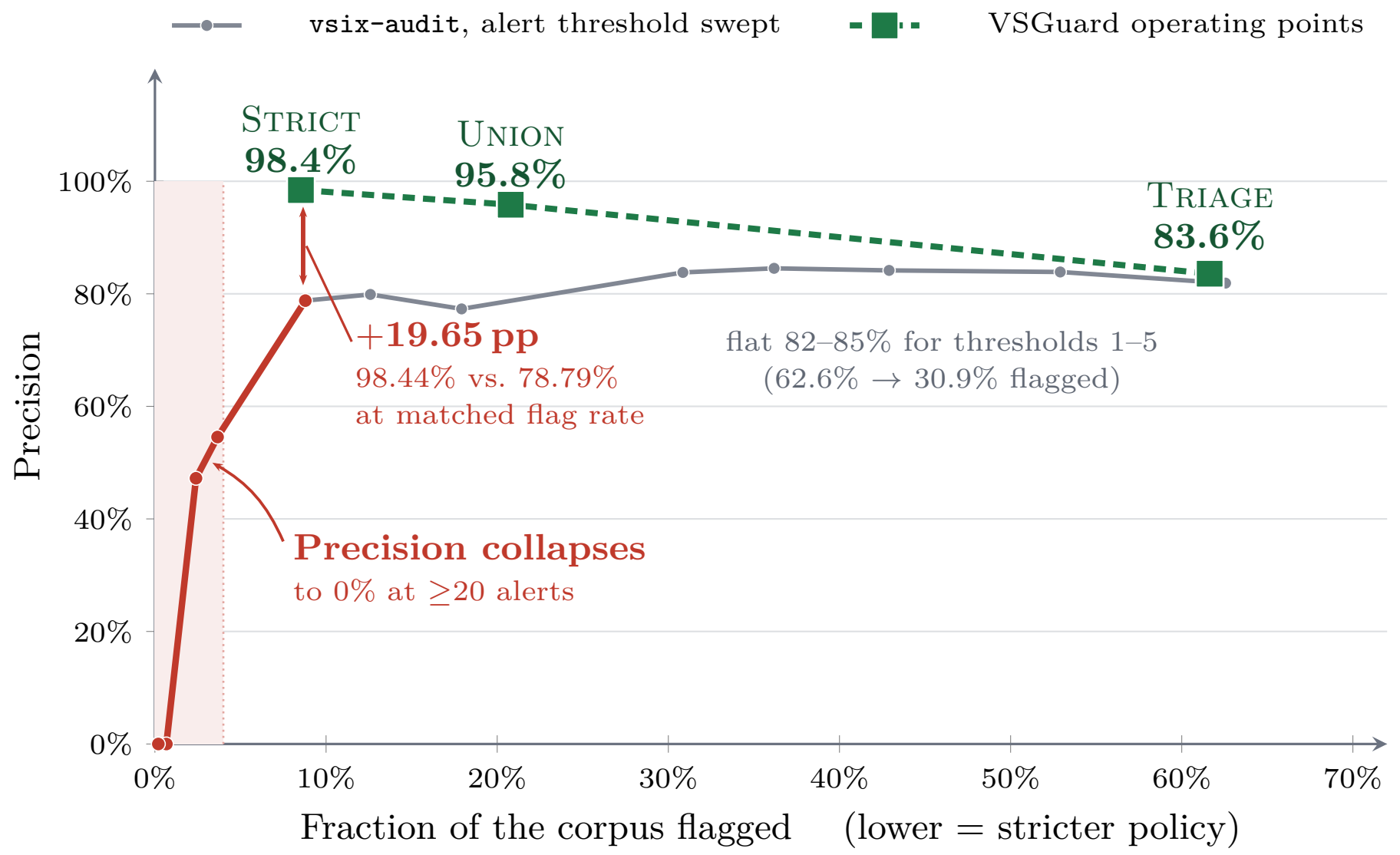
\begin{figure}[!htb]
\centering
\input{figures/pgf/fig05_baseline_matched}
\caption{Precision versus flagged corpus fraction on the group-disjoint split. At a matched flag rate ($\approx$8.5\%), VSGuard \textsc{Strict} is 19.65\,pp above \texttt{vsix-audit}; tightening \texttt{vsix-audit}'s threshold (red, shaded) makes its precision collapse instead of rise.}
\label{fig:baseline}
\end{figure}

Figure~\ref{fig:baseline} reveals a structural limitation of pure static alert counting across the entire operating range. Sweeping \texttt{vsix-audit}'s critical-alert threshold from 1 to 5 holds precision flat at $81.90\%$--$84.53\%$ (flagging $62.56\%$ down to $30.85\%$ of the corpus), but tightening the threshold further causes precision to \emph{collapse} rather than rise: below $4\%$ flagged ($\ge 12$ alerts), precision drops to $54.55\%$ and reaches $0.00\%$ at $\ge 20$ alerts ($0.67\%$ flagged). This non-monotonic inversion occurs because large benign developer tools, including compilers, language servers, and bundlers accumulate dozens of static matches, whereas compact malware often triggers only a few rules. A higher alert-count threshold can therefore exclude malicious extensions while retaining complex benign ones. In contrast, VSGuard's precision rises monotonically as the decision policy tightens, remaining strictly above \texttt{vsix-audit} at all three operating points: $83.57\%$ at \textsc{Triage} ($61.63\%$ flagged), $95.83\%$ at \textsc{Union} ($20.79\%$ flagged, more than 12 percentage points above \texttt{vsix-audit} at comparable flag rates), and $98.44\%$ at \textsc{Strict} ($8.53\%$ flagged, with a $14\times$ lower FPR). Cross-stage corroboration and behavioral chains thus preserve high precision precisely in the low-flag-rate regime required for automated marketplace gating.

\subsection{Static latency and backtracking overhead}
\label{subsec:latency}

Table~\ref{tab:latency} reports standalone static scanning time on the 1{,}167
DataDog extensions. VSGuard's early-exit mode takes a median of 0.13\,s
($p_{90}=0.48$\,s, maximum 2.15\,s); its 0.24\,s mean corresponds to about
15{,}000 extensions per hour on one worker. GuardDog's YARA engine is
$22.7\times$ slower at $p_{90}$ (10.92\,s) and peaks at 198.18\,s due to
catastrophic regex backtracking on minified bundles; \texttt{vsix-audit} peaks
at 70.08\,s. To measure end-to-end wall-clock cost on one worker (Intel Core
i5-12400F, 16\,GB RAM, Node.js v24.19.0), we drew a balanced sample of 40
extensions (20 benign, 20 malicious; 4\,KB to 12.5\,MB). Seven were theme or
snippet packs without a JavaScript entry point. These took a median of
0.24\,s and were excluded from the executable timing results.

\begin{table}[!htb]
\centering\footnotesize
\caption{Standalone static scanning latency (in seconds) per extension on the DataDog corpus}
\label{tab:latency}
\begin{tabular}{@{}lrrr@{}}
\toprule
Scanner & Median & $p_{90}$ & Maximum \\
\midrule
\rowcolor[HTML]{EEEEEE}
VSGuard (early exit) & 0.13 & 0.48 & 2.15 \\
Datadog GuardDog & 0.51 & 10.92 & 198.18 \\
\rowcolor[HTML]{EEEEEE}
\texttt{vsix-audit} & 0.77 & 6.63 & 70.08 \\
\bottomrule
\end{tabular}
\end{table}

Across the remaining 33 executable extensions (16 benign and 17 malicious),
the complete two-stage pipeline takes a median of 19.35\,s ($p_{90}=22.13$\,s),
consisting of 0.22\,s ($p_{90}=4.42$\,s) for full Stage~1 static analysis and
18.07\,s ($p_{90}=21.94$\,s) for Stage~2 dynamic detonation. Stage~2 dominates
wall-clock runtime because interactive replay waits 120 to 1{,}000\,ms between
each of the 48 replayed editor events and command callbacks so pending promises
can settle; the virtual clock itself advances 366 logical days in under a
second, and batch mode shortens these settle delays to 2--10\,ms.

\subsection{Why dynamic analysis records no events}
Despite its 49 mocked APIs and 366-day virtual clock, the sandbox recorded no
events for 64 of the 123 confirmed malicious DataDog extensions. These silent runs account for 64 of the 81 \textsc{Strict} false negatives on DataDog. Table~\ref{tab:silent} breaks down the root causes of these 64 silent runs: manual inspection attributed 46 ($71.88\%$) to harness limitations, most frequently an unmocked API throwing during activation (26 runs). Of the
remaining 18 extensions, 12 ran to completion without triggering a payload, and six lacked a JavaScript entry point.

\begin{table}[!htb]
\centering\footnotesize
\caption{Root-cause breakdown of silent DataDog malicious extensions}
\label{tab:silent}
\setlength{\tabcolsep}{6pt}
\resizebox{0.90\textwidth}{!}{%
\begin{tabular}{@{}lrl@{}}
\toprule
Failure mode & Count & Category \\
\midrule
\rowcolor[HTML]{EEEEEE}
\texttt{activate()} threw synchronously on unmocked API & 26 & Harness gap \\
Module body failed to load (webpack/native) & 15 & Harness gap \\
\rowcolor[HTML]{EEEEEE}
Sub-module \texttt{require()} failed & 3 & Harness gap \\
\texttt{activate()} returned a rejected promise & 2 & Harness gap \\
\rowcolor[HTML]{EEEEEE}
Ran to completion, no payload fired & 12 & Unmet trigger / dead payload \\
No JavaScript entry point (themes/packs) & 6 & Non-executable \\
\midrule
\textbf{Total} & \textbf{64} & $46$ harness ($72\%$) / $18$ intrinsic \\
\bottomrule
\end{tabular}%
}
\end{table}

\subsection{Case studies}
The following three cases illustrate how static indicators, runtime evidence and sandbox API coverage affect different classes of scanner.

\subsubsection{Case 1: GlassWorm encrypted payload and blockchain C2.}
GlassWorm~\cite{koi2025glassworm} evades keyword-based and signature-based scanners (e.g., YARA or regex-based rules) by hiding an AES-256-CBC encrypted payload in invisible Unicode variation selectors and deriving the decryption key at runtime. In Stage~1, the obfuscation normalizer strips the variation selectors, which are treated as a Supporting indicator because unpaired variation selectors achieved 0\% precision during development calibration (Section~\ref{subsec:stage1}). In GlassWorm, the AST engine flags the decrypted output flowing into a dynamic code sink. In Stage~2, locale spoofing bypasses the host-locale gate and the virtual clock fast-forwards a 15-minute timer in under a second; the malware then retrieves its C2 address from a Solana transaction memo and invokes \texttt{child\_process.exec}, completing chain $C_3$ (Table~\ref{tab:chains}). Together the two stages yield a \textsc{Strict} verdict ($S=92$).

\subsubsection{Case 2: Webhook credential theft with multi-layer encoding.}
The \path{longguanghui.baiteda-vscode-i18n} family and \path{Trent-Tompkins.claude-codex-black-edition} masquerade as a language helper and an AI coding assistant, respectively. On activation, the extensions collect workspace \texttt{.env} files and OAuth tokens, wrap the data in three encoding layers (JSON escaping, URL encoding, and Base64URL), and exfiltrate it via POST requests to \texttt{open.feishu.cn} webhooks or hijack active GitHub sessions. Because alerting on credential reads alone would trigger false positives on benign formatters, VSGuard plants canary tokens inside decoy files, unwraps all three encoding layers on outbound traffic, and matches the planted token to confirm that the decoy value reached an outbound request ($C_1$, Table~\ref{tab:chains}). The same trace also links credential access to external communication ($C_2$, Table~\ref{tab:chains}). Appendix~\ref{sec:appendix} examines all 76 extensions that read a planted canary: only ten samples from these two families produced an outbound token match, whereas none of the 24 benign controls that read a decoy file triggered the taint check.

\subsubsection{Case 3: AI-assistant namespace hijacking via \texttt{vscode.lm}.}
A campaign of 22 rebranded ``AI assistant'' extensions illustrates how a single missing API mock can limit coverage across an entire malware family. Every sample invoked \path{vscode.lm.registerLanguageModelChatProvider} on the second line of \texttt{activate()}. Without a mock for this API, \texttt{activate()} threw an \texttt{is not a function} error and terminated silently. Once mocks for \texttt{vscode.lm} and \texttt{vscode.chat} were added, all 22 extensions activated successfully and 13 attempted outbound connections to LLM-proxy and C2 servers. The number of samples flagged by \textsc{Triage} increased from four to 16 of 22 samples.

\rqsummary{RQ1}{\textsc{VSGuard} outperforms existing static scanners in precision and latency while providing high-fidelity dynamic confirmation. On the held-out DataDog split, Stage~1 Primary cuts false positives by 88.46\% and raises precision $5.7\times$ over GuardDog Critical (59.46\% vs.\ 10.34\%; FPR 2.84\% vs.\ 24.57\%). On the group-disjoint split, it achieves 98.44\% precision versus 78.79\% for \texttt{vsix-audit} (at a matched $\approx 8.53\%$ flag rate) with a 0.13\,s median static scan time (max 2.15\,s vs.\ 198.18\,s for GuardDog and 70.08\,s for \texttt{vsix-audit}). Dynamically, canary taint tracking confirms all 10 credential stealers with zero false positives, and 72\% of silent runs stem from missing API mocks rather than evasion.}

\section{RQ2: Dataset Leakage and Generalization}
\label{sec:rq2}


Table~\ref{tab:app_contamination} shows that auditing all 4{,}957 extensions by file content rather than package name exposes substantial cross-corpus overlap under naive splitting: 81 archives are byte-identical across DataDog and VSMEx, 106 of the 123 malicious DataDog extensions share an identity group with VSMEx samples, and 20 of the 65 holdout samples are versions or rebrands of development samples. Under \textsc{Strict}, MCC drops from $+0.488$ on the name-based DataDog holdout split to $+0.207$ on the group-disjoint split, a $0.281$ gap that bounds leakage-induced inflation. All subsequent experiments therefore use the clean group-disjoint and temporal splits.

\subsection{End-to-end detection and the cost of corroboration}
\label{subsec:e2e}

Table~\ref{tab:e2e} summarizes end-to-end detection on both clean splits,
alongside the threshold-free ROC and precision--recall curves in
Figure~\ref{fig:roc}. Under an FPR below 1\%, \textsc{Strict} reaches $98.44\%$
precision and $12.63\%$ recall on the group-disjoint split (MCC $+0.21$), and
$97.62\%$ precision with $14.77\%$ recall on the temporal split (MCC $+0.27$).

\begin{table}[!htb]
\centering\footnotesize
\caption{End-to-end performance on the code-level test sets of the
group-disjoint and temporal splits. Flag is the fraction of samples flagged;
bold marks the best recall and MCC per split.}
\label{tab:e2e}
\setlength{\tabcolsep}{4pt}
\resizebox{\textwidth}{!}{%
\begin{tabular}{@{}llrrrrl@{}}
\toprule
Split & Configuration & Flag (\%) & Prec.\ (\%) & Rec.\ (\%) & FPR (\%) & MCC [95\% CI] \\
\midrule
\rowcolor[HTML]{EEEEEE}
Group-disjoint & \textsc{Strict} & 8.53 & 98.44 & 12.63 & 0.40 & $+0.21$ [$+0.18,+0.23$] \\
   & Static alone & 16.19 & 94.65 & 23.05 & 2.58 & $+0.26$ [$+0.23,+0.29$] \\
\rowcolor[HTML]{EEEEEE}
   & Dynamic alone & 12.13 & 96.15 & 17.54 & 1.39 & $+0.23$ [$+0.20,+0.26$] \\
   & \textsc{Union} & 20.79 & 95.83 & \textbf{29.96} & 2.58 & $\mathbf{+0.32}$ [$+0.29,+0.35$] \\
\addlinespace[2pt]
\rowcolor[HTML]{EEEEEE}
Temporal & \textsc{Strict} & 7.94 & 97.62 & 14.77 & 0.40 & $+0.27$ [$+0.23,+0.30$] \\
   & Static alone & 17.67 & 93.05 & 31.35 & 2.58 & $+0.38$ [$+0.33,+0.42$] \\
\rowcolor[HTML]{EEEEEE}
   & Dynamic alone & 11.91 & 94.44 & 21.44 & 1.39 & $+0.31$ [$+0.27,+0.35$] \\
   & \textsc{Union} & 22.31 & 94.49 & \textbf{40.18} & 2.58 & $\mathbf{+0.45}$ [$+0.41,+0.49$] \\
\bottomrule
\end{tabular}%
}
\end{table}

When an unseen malicious extension activates in the sandbox, Stage~2 convicts
$29.10\%$ of samples on the group-disjoint split and $32.51\%$ on the temporal
split, producing the Dynamic-alone results in Table~\ref{tab:e2e}. Across all
4{,}957 packages, the behavioral chains in Table~\ref{tab:chains} match 257
malicious extensions and upgrade 104 of them beyond base dynamic rules, while
introducing no new benign convictions (both benign controls matched by $C_4$
already triggered base dynamic rules). Timer-based execution is also common
outside GlassWorm. Across the full corpus, the virtual clock fired scheduled
timers in 777 malicious packages versus 60 benign controls, advancing logical
time in 352 malicious runs and jumping by at least one day in 205 of them.
Within unseen dynamic \textsc{Malicious} detections, timers fired in 87 of 175
cases ($49.71\%$) on the group-disjoint split (50 advancing virtual time, 19 by
at least a day) and in 57 of 119 cases ($47.90\%$) on the temporal split (46
advancing virtual time, 17 by at least a day).

Waiting for dynamic confirmation costs substantial recall. On the
group-disjoint split, \textsc{Strict} downgrades 173 static true positives to
\textsc{Suspicious} in order to prevent 11 false positives
(Table~\ref{tab:app_branch} in Appendix~\ref{sec:appendix_audit}). Keeping
those static verdicts under \textsc{Union}, a policy chosen on the training
split, lifts recall to $29.96\%$ (MCC $+0.32$) on the group-disjoint split and
$40.18\%$ (MCC $+0.45$) on the temporal split (Table~\ref{tab:e2e}). On the
group-disjoint split, \textsc{Union} beats \textsc{Strict}, static alone, and
dynamic alone with $p<10^{-13}$ in each paired McNemar test. \textsc{Union}
still holds uncorroborated dynamic convictions at \textsc{Suspicious} because
that branch reached only $54.55\%$ precision (six true versus five false
positives) before behavioral chains were added. With chains enabled, its
precision climbs to $90.74\%$ (49/5, Table~\ref{tab:app_branch}); promoting it
into a full static-or-dynamic union would raise recall to $34.87\%$ (MCC
$+0.34$) on the group-disjoint split and $46.85\%$ (MCC $+0.49$) on the
temporal split at $3.58\%$ FPR.

We also audited every static \textsc{Malicious} verdict to check whether
Stage~1 relies on known indicator lists. Among the 230 static true positives on
the group-disjoint split, 168 ($73.04\%$) match AST call-shape rules together
with behavioral signatures for Discord or Slack webhooks (98), executable
downloads or droppers (50), hidden or encoded PowerShell (45 and 24), and
credential or wallet stealers (35). Only 17 samples hit the extension-ID
blocklist and seven match malware-specific C2 domains; dropping those 17 ID
matches barely moves the group-disjoint metrics (\textsc{Strict} $12.22\%$
recall, MCC $+0.20$; \textsc{Union} $28.66\%$, MCC $+0.31$). On the temporal
split (555 removals from 2026-03-01 onward), even though the offline threat
index was frozen on 2026-08-13, a per-sample check found zero indicator
leakage: no test sample matches the ID blocklist or a malware-specific C2
domain, all 88 webhook alerts match generic \texttt{discord.com/api/webhooks}
endpoints, and 142 of 174 static convictions fire AST rules. The higher recall
on newer removals comes from a higher share of webhook-stealer and PowerShell
families rather than lookahead.

\subsection{Prevalence sensitivity}

Malicious extensions account for 998 of 1{,}501 group-disjoint test samples ($66.49\%$, Table~\ref{tab:dataset_splits}), substantially exceeding typical marketplace base rates. Holding each policy's group-disjoint recall and FPR from Table~\ref{tab:e2e} fixed, expected precision at prevalence $\pi$ is given by $\mathrm{Precision}(\pi) = \pi\,\mathrm{recall} / \bigl(\pi\,\mathrm{recall} + (1-\pi)\,\mathrm{FPR}\bigr)$. At a pre-filtered feed prevalence of $\pi = 10\%$, expected precision reaches $77.89\%$ for \textsc{Strict}, $56.34\%$ for \textsc{Union}, and $49.84\%$ for static alone. At lower marketplace-wide base rates, false positives dominate raw alerts: at $\pi = 1\%$, expected precision falls to $24.28\%$ for \textsc{Strict} and $10.48\%$ for \textsc{Union}; at $\pi = 0.1\%$, it drops to $3.08\%$ and $1.15\%$, respectively. Because of its $0.40\%$ FPR (Table~\ref{tab:e2e}), \textsc{Strict} preserves the highest precision under low prevalence, making it well suited for automated pre-publication holds rather than unattended permanent bans, whereas \textsc{Union} ($29.96\%$ recall) and \textsc{Triage} ($77.45\%$ recall) serve to prioritize human review queues. Consequently, precision values evaluated across datasets with differing base rates are not directly comparable.

\begin{figure}[!htb]
\centering
\input{figures/pgf/fig06_roc_pr}
\caption{Threshold-free evaluation of fused score $S$: (a)~ROC and (b)~precision--recall (PR) curves on group-disjoint and temporal splits. Shading denotes group-disjoint AUC; squares mark VSGuard's three group-disjoint operating points. PR depends on prevalence ($66.49\%$ malicious on group-disjoint).}
\label{fig:roc}
\end{figure}
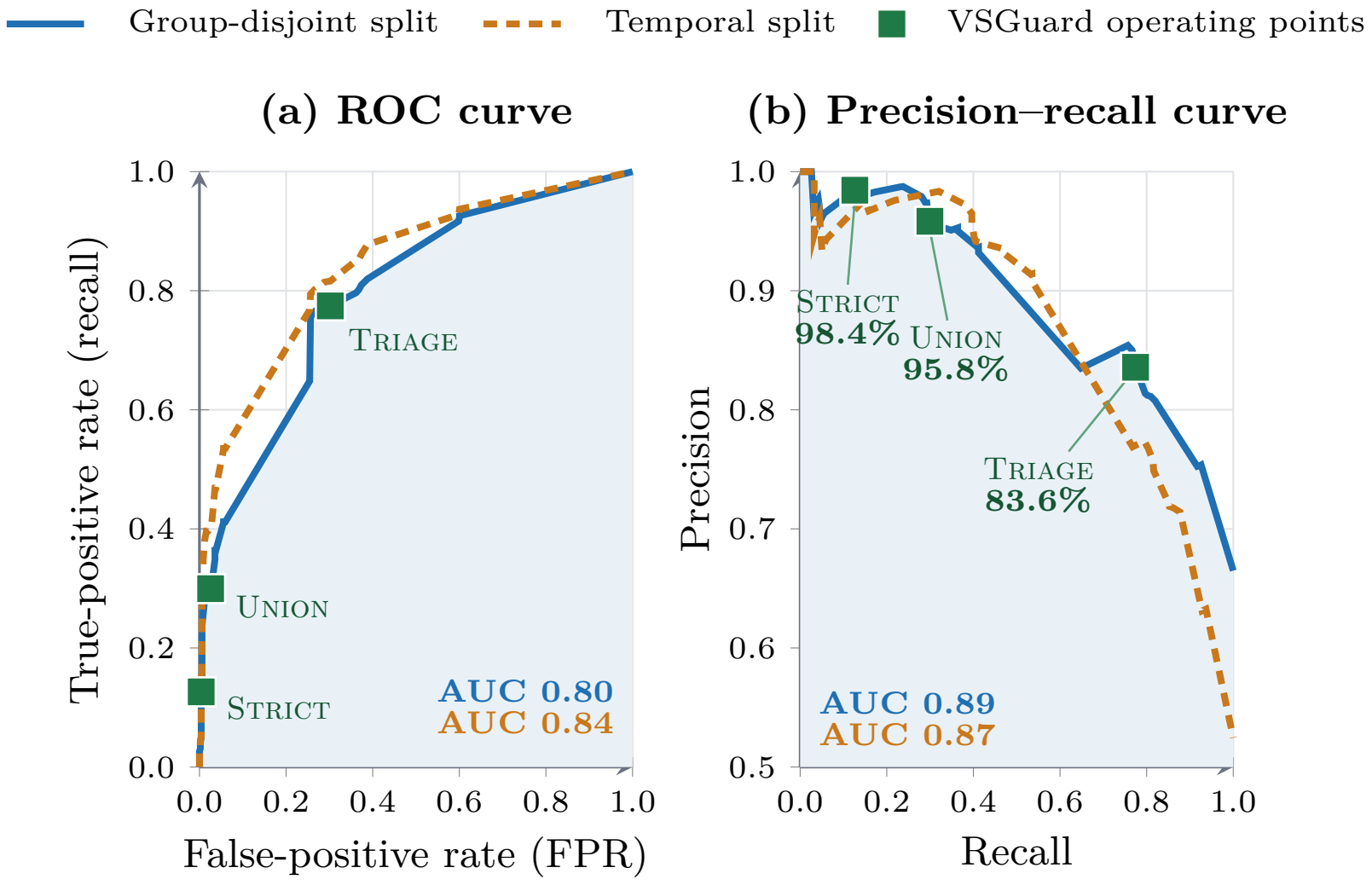

Figure~\ref{fig:roc} complements these fixed operating points with threshold-free curves over the fused score $S\in[0,100]$. The area under the ROC curve is $0.80$ on the group-disjoint split and $0.84$ on the temporal split, and the area under the precision--recall curve is $0.89$ and $0.87$, respectively. \textsc{Strict}, \textsc{Union}, and \textsc{Triage} are three points on the same group-disjoint curves.

\rqsummary{RQ2}{Splitting by package name hides duplicates and shared families,
leaving an MCC gap of up to 0.28 between the naive DataDog holdout ($+0.49$) and
the group-disjoint split ($+0.21$). On the clean splits, \textsc{Union} beats
\textsc{Strict}, static alone, and dynamic alone ($p<10^{-13}$), reaching
29.96\% recall (MCC $+0.32$, ROC-AUC $0.80$) on unseen families and 40.18\%
recall (MCC $+0.45$, ROC-AUC $0.84$) on newer removals with zero temporal
blocklist leakage. At low prevalence, \textsc{Strict} preserves the highest
precision (77.9\% at $\pi=10\%$; 24.3\% at $\pi=1\%$) via its 0.40\% FPR.}

\section{Threats to Validity}
\label{sec:discussion}

\paragraph{Construct validity: benign controls versus safe software}
Our 1{,}044 benign controls are popular extensions that cleared three blocklists rather than formally verified software. Running UntrustIDE's CodeQL queries~\cite{lin2024untrustide,codeql} on 150 controls (114 decisive runs, 8.89 machine-hours) flagged dangerous data flows in 10 extensions ($8.8\%$, 95\% CI $[4.8\%,15.4\%]$). Since benign extensions can harbor latent vulnerabilities~\cite{liu2024secrets}, treating all controls as strictly safe may inflate apparent false positives; we thus report our $0.40\%$ (\textsc{Strict}) and $2.58\%$ (\textsc{Union}) false-positive rates (shown in Table~\ref{tab:e2e}) conservatively as measured.

\paragraph{Internal validity: instrumentation and execution coverage}
\label{subsec:internal_validity}
Three internal threats affect runtime fidelity. First, dynamic recall depends on API mock coverage: $72\%$ of silent runs (Table~\ref{tab:silent}) stem from unmodeled APIs, requiring ongoing mock expansion (e.g., \texttt{vscode.lm}). Second, adversaries can gate payloads behind uncommon UI triggers (custom keybindings, specific file types, webview clicks), accounting for 12 ``unmet trigger'' cases in Table~\ref{tab:silent}. Third, Stage~2 uses in-process instrumentation inside a Node.js \texttt{vm} rather than a hardened boundary; targeted extensions could tamper with hooks or \texttt{require.cache}, call unhooked internals (falling back to Stage~1), or escape the \texttt{vm} via prototype-chain traversal. While our lab host was sinkholed, production deployments should freeze hook descriptors (or use SES compartments) and isolate Stage~2 workers in unprivileged, network-disabled containers or microVMs (e.g., rootless Docker with \texttt{seccomp}, gVisor, or Firecracker) with OS-level syscall telemetry, read-only root filesystems, and strict timeouts.

\paragraph{External validity: scope and temporal concept drift}
Two factors constrain generalizability. First, because we analyze code and runtime behavior rather than marketplace metadata, pure name impersonation or typosquatting without malicious payloads falls outside scope and requires complementary publisher-reputation checks. Second, extension malware evolves rapidly~\cite{rosenzweig2025noteasy,pendlebury2019tesseract}, risking detector degradation as attackers adopt WebAssembly or native binaries, rotate C2/webhooks, split payloads across updates, or target emerging APIs like \texttt{vscode.lm}. To evaluate temporal drift without post-hoc tuning, we pre-register a prospective post-freeze protocol keeping all rules and thresholds frozen until at least 555 code-level removals accumulate (power projections in Table~\ref{tab:app_a3_power}, Appendix~\ref{sec:appendix_audit}).




\section{Conclusion}

We presented \textsc{VSGuard}, a two-stage detector combining an eight-module AST static pre-filter with a virtual-time sandbox, value-level taint tracking, multi-step behavioral chains, and continuous risk scoring, alongside leakage-audited group-disjoint and temporal benchmarks to evaluate generalization against unseen campaigns.

Auditing 4{,}957 extensions showed that package-name splits leak malware families across train and test boundaries, inflating MCC by up to $0.281$. Under leakage-free evaluation, Stage~1 Primary cuts false positives by $88.5\%$ and raises precision $5.7\times$ over Datadog GuardDog Critical on the held-out DataDog test set ($0.13\,\mathrm{s}$ median latency), while \textsc{Union} achieves $+0.32$ MCC on the group-disjoint split and $+0.45$ MCC on the temporal split.

Future work includes integrating code property graphs to trace heavily obfuscated static data flows, applying time-decaying feature weights to phase out stale threat indicators, and leveraging active learning near the \textsc{Triage} boundary to adapt to concept drift with minimal labeling overhead.

\noindent\textbf{Code \& Data Availability.} Our code and replication data are available at \url{https://anonymous.4open.science/r/vsguard-dimva2027}.
\clearpage
\bibliographystyle{splncs04}
\bibliography{refs}

\clearpage
\appendix
\section{Micro-validation of closed-loop taint tracking}
\label{sec:appendix}
To verify that the taint engine confirms theft rather than merely flagging
credential-file reads, we examine every extension that read a planted canary.
Of the 76 such extensions among all 4{,}957, exactly 10 transition to confirmed
exfiltration: \path{Trent-Tompkins.claude-codex-black-edition@1.0.1} and nine
versions of \texttt{longguanghui.baiteda-vscode-i18n}. The remaining 66 only
read the canary and stay \textsc{Suspicious}; 24 of them are benign workspace
indexers, none of which triggers the taint check. Because the ten confirmed
cases come from two families, this result shows that the mechanism works rather
than how often it fires across families. The decoder recursively unwraps four
encodings (JSON escaping, URL encoding, Base64/Base64URL, and hex) through up
to three nested layers before matching, so confirmation requires the secret
value itself, not just a path resembling a credential file, to leave the host.

\section{Extended benchmark audit and diagnostic tables}
\label{sec:appendix_audit}
\begin{table}[!ht]
\centering
\scriptsize
\setlength{\tabcolsep}{4pt}
\caption{Contamination relations admitted by hashing by package name
(\texttt{sha1(id@version)}), measured via content-based identity across 4{,}957
extensions.}
\label{tab:app_contamination}
\begin{tabular}{@{}p{0.78\linewidth}r@{}}
\toprule
Contamination relation across the 4{,}957-extension corpus & Measured count \\
\midrule
\rowcolor[HTML]{EEEEEE}
Archives byte-identical across DataDog and VSMEx (SHA-256 archive digest) & 81 \\
DataDog malicious samples sharing an identity group with VSMEx samples & 106 of 123 \\
\rowcolor[HTML]{EEEEEE}
DataDog holdout samples that are versions or rebrands of development samples & 20 of 65 \\
Identical archives stored twice inside one corpus and analyzed twice & 13 \\
\rowcolor[HTML]{EEEEEE}
Identical archives carrying conflicting benign and malicious labels & 1 \\
\bottomrule
\end{tabular}
\end{table}

\begin{table}[!ht]
\centering
\scriptsize
\setlength{\tabcolsep}{3.5pt}
\caption{Decision branches of the \textsc{Strict} policy on the group-disjoint
split. The two static-only branches (static \textsc{Malicious} without dynamic
corroboration) hold 173 true and 11 false positives (94.02\% precision);
\textsc{Union} convicts them, whereas \textsc{Strict} lowers them to
\textsc{Suspicious}.}
\label{tab:app_branch}
\begin{tabular}{@{}p{0.62\linewidth}rrr@{}}
\toprule
Branch & TP & FP & Precision \\
\midrule
\rowcolor[HTML]{EEEEEE}
Convicted: dynamic \textsc{Malicious} + static corroboration & 126 & 2 & 98.44\% \\
\multicolumn{4}{@{}l}{Lowered to \textsc{Suspicious}:} \\
\rowcolor[HTML]{EEEEEE}
\quad static \textsc{Malicious}, sandbox ran but did not convict & 124 & 6 & 95.38\% \\
\quad static \textsc{Malicious}, sandbox could not activate & 49 & 5 & 90.74\% \\
\rowcolor[HTML]{EEEEEE}
\quad dynamic \textsc{Malicious}, static \textsc{Benign} & 49 & 5 & 90.74\% \\
\bottomrule
\end{tabular}
\end{table}

\begin{table}[!ht]
\centering
\scriptsize
\setlength{\tabcolsep}{3.5pt}
\caption{Projected statistical power of the prospective post-freeze protocol by
collection window, replayed on the VSMEx removal timeline against 503 benign
controls with the rule set frozen when the protocol was defined. At 24 days the
95\% bootstrap CI on MCC still includes zero; from 30 days it excludes zero,
and from 120 days its width falls below 0.07. Point MCC varies with the
families captured in each window.}
\label{tab:app_a3_power}
\begin{tabular}{@{}rrrrrl@{}}
\toprule
Window & Total removals & Code-level & Point MCC & 95\% CI width & Excludes zero? \\
\midrule
\rowcolor[HTML]{EEEEEE}
24\,d  & 730     & 148     & $+0.08$ & 0.19 & No ($[-0.03, +0.16]$) \\
30\,d  & 929     & 193     & $+0.10$ & 0.16 & Yes \\
\rowcolor[HTML]{EEEEEE}
60\,d  & 1{,}406 & 331     & $+0.16$ & 0.11 & Yes \\
90\,d  & 1{,}807 & 369     & $+0.15$ & 0.10 & Yes \\
\rowcolor[HTML]{EEEEEE}
120\,d & 2{,}544 & 596     & $+0.24$ & 0.06 & Yes \\
180\,d & 3{,}386 & 1{,}001 & $+0.18$ & 0.05 & Yes \\
\rowcolor[HTML]{EEEEEE}
240\,d & 3{,}596 & 1{,}099 & $+0.18$ & 0.04 & Yes \\
\bottomrule
\end{tabular}
\end{table}

\end{document}

%% file: figures/pgf/fig01_pipeline.tex
\begingroup
\hyphenpenalty=10000 \exhyphenpenalty=10000 \tolerance=9999 \emergencystretch=3em
\definecolor{cInk}     {HTML}{1B2430}
\definecolor{cGrey}    {HTML}{6B7280}
\definecolor{cInFill}  {HTML}{FDECEC}
\definecolor{cInLine}  {HTML}{C0392B}
\definecolor{cStFill}  {HTML}{E8F1FB}
\definecolor{cStLine}  {HTML}{1F6FB2}
\definecolor{cDyFill}  {HTML}{FDF1E0}
\definecolor{cDyLine}  {HTML}{C9781A}
\definecolor{cTaFill}  {HTML}{F4EAF8}
\definecolor{cTaLine}  {HTML}{7D3C98}
\definecolor{cFuFill}  {HTML}{E7F5EC}
\definecolor{cFuLine}  {HTML}{1E7A47}
\definecolor{cOutFill} {HTML}{F1F2F4}

\begin{tikzpicture}[
  font=\footnotesize,
  >={Stealth[length=4pt,width=3pt]},
  line width=0.55pt,
  box/.style      ={rounded corners=2pt, draw=cInk, fill=white, align=center,
                    inner xsep=2.8pt, inner ysep=2.0pt, font=\scriptsize},
  inbox/.style    ={box, draw=cInLine, fill=cInFill, text width=114mm,
                    inner ysep=3.6pt, minimum height=6.0mm},
  stepS/.style    ={box, draw=cStLine, fill=cStFill, text width=54mm},
  stepD/.style    ={box, draw=cDyLine, fill=cDyFill, text width=54mm},
  taintbox/.style ={box, draw=cTaLine, fill=cTaFill, text width=54mm},
  fusion/.style   ={box, draw=cFuLine, fill=cFuFill, text width=55mm},
  verdict/.style  ={box, draw=cFuLine, fill=white, font=\scriptsize\bfseries,
                    text width=21mm, minimum height=3.8mm, inner ysep=1.2pt},
  artifact/.style ={box, draw=cGrey, fill=cOutFill, text width=27mm,
                    minimum height=13.4mm, inner ysep=2.0pt, font=\scriptsize},
  lane/.style     ={rounded corners=3pt, line width=0.7pt, dashed,
                    dash pattern=on 2.2pt off 1.5pt},
  hdr/.style      ={font=\scriptsize\bfseries, align=center, inner sep=0.8pt,
                    text width=55mm},
  tag/.style      ={font=\scriptsize\itshape, text=cGrey, align=center, fill=white,
                    inner xsep=2.2pt, inner ysep=0.6pt},
  elab/.style     ={font=\scriptsize\bfseries, text=cInk, fill=white, inner sep=1.2pt},
  flow/.style     ={->, draw=cInk, line width=0.6pt},
  bus/.style      ={draw=cInk, line width=0.6pt},
]

\def\lx{-31.5mm}
\def\rx{ 31.5mm}

\node[inbox] (l0) at (0,0)
     {\textbf{\texttt{.vsix} package} $\rightarrow$
      \textbf{Staging buffer} (unpack \& disarm manifest)};

\draw[bus]  (l0.south) -- (0,-7.5mm);
\draw[bus]  (\lx,-7.5mm) -- (\rx,-7.5mm);
\draw[flow] (\lx,-7.5mm) -- (\lx,-11.0mm);
\draw[flow] (\rx,-7.5mm) -- (\rx,-11.0mm);
\node[tag] at (0,-7.5mm) {Stages 1 and 2 run on \emph{every} sample};

\node[hdr, text=cStLine, anchor=north] (h1) at (\lx,-12.5mm)
     {STAGE 1: Static Pre-Filter};
\node[stepS, below=1.4mm of h1] (s1a)
     {Deobfuscation normalizer};
\node[stepS, below=1.5mm of s1a] (s1b)
     {\texttt{acorn} AST \& signature rules};
\node[stepS, below=1.5mm of s1b] (s1c)
     {Two-tier scoring \& early exit};
\draw[flow] (s1a) -- (s1b);
\draw[flow] (s1b) -- (s1c);

\node[hdr, text=cDyLine, anchor=north] (h2) at (\rx,-12.5mm)
     {STAGE 2: Dynamic Sandbox};
\node[stepD, below=1.4mm of h2] (s2a)
     {Node.js hooks (15) \& 49 \texttt{vscode.*} mocks};
\node[stepD, below=1.5mm of s2a] (s2b)
     {366-day virtual clock \& anti-evasion};
\node[taintbox, below=1.5mm of s2b] (taint)
     {3-layer canary taint \& chains ($C_1$--$C_5$)};
\draw[flow] (s2a) -- (s2b);
\draw[flow] (s2b) -- (taint);

\begin{scope}[on background layer]
  \node[lane, draw=cStLine, fill=cStFill!30,
        fit=(h1)(s1c), inner xsep=1.8mm, inner ysep=1.5mm] (lane1) {};
  \node[lane, draw=cDyLine, fill=cDyFill!30,
        fit=(h2)(taint), inner xsep=1.8mm, inner ysep=1.5mm] (lane2) {};
\end{scope}

\node[fusion, anchor=north west] (fuse) at ([yshift=-11.5mm]lane2.south -| lane1.south west)
     {\textbf{STAGE 3: Fusion Engine}\\[0.8pt]
      {\scriptsize Strict / Union gates \& score $S \in [0, 100]$}};

\node[verdict, anchor=west] (vsus) at ($(fuse.east)+(5.0mm,0)$) {SUSPICIOUS};
\node[verdict, above=1.0mm of vsus] (vmal) {MALICIOUS};
\node[verdict, below=1.0mm of vsus] (vben) {BENIGN};

\node[artifact, anchor=west] (out) at ($(vsus.east)+(5.0mm,0)$)
     {\textbf{Outputs}\\[1.0pt]Verdict \& score $S$\\Trace \& report};

\coordinate (fin) at ($(fuse.north)+(0,4.5mm)$);
\draw[bus]  (lane1.south) -- (lane1.south |- fin);
\draw[bus]  (lane2.south) -- (lane2.south |- fin);
\node[elab] at ($(lane1.south |- fin)+(0,3.2mm)$) {Static score};
\node[elab] at ($(lane2.south |- fin)+(0,3.2mm)$) {Dynamic score};
\draw[bus]  (lane1.south |- fin) -- (lane2.south |- fin);
\draw[bus]  (fin) -- (lane1.south |- fin);
\draw[flow] (fin) -- (fuse.north);

\coordinate (vhub) at ($(fuse.east)+(2.5mm,0)$);
\draw[bus]  (fuse.east) -- (vhub);
\draw[bus]  (vhub|-vmal.west) -- (vhub|-vben.west);
\draw[flow] (vhub|-vmal.west) -- (vmal.west);
\draw[flow] (vhub|-vsus.west) -- (vsus.west);
\draw[flow] (vhub|-vben.west) -- (vben.west);

\coordinate (ohub) at ($(vsus.east)+(2.5mm,0)$);
\draw[bus]  (vmal.east) -- (ohub|-vmal.east);
\draw[bus]  (vsus.east) -- (ohub|-vsus.east);
\draw[bus]  (vben.east) -- (ohub|-vben.east);
\draw[bus]  (ohub|-vmal.east) -- (ohub|-vben.east);
\draw[flow] (ohub) -- (out.west);

\end{tikzpicture}
\endgroup

%% file: figures/pgf/fig05_baseline_matched.tex
\begin{tikzpicture}[font=\footnotesize]
\begin{axis}[
  width=\linewidth, height=74mm,
  xlabel={Fraction of the corpus flagged \quad (lower $=$ stricter policy)},
  ylabel={Precision},
  xlabel style={font=\footnotesize, yshift=1pt},
  ylabel style={font=\footnotesize, yshift=-2pt},
  xmin=0, xmax=0.72,
  ymin=0, ymax=1.2,
  xtick={0,0.1,0.2,0.3,0.4,0.5,0.6,0.7},
  xticklabel={\pgfmathparse{\tick*100}\pgfmathprintnumber[fixed,precision=0]{\pgfmathresult}\%},
  ytick={0,0.2,0.4,0.6,0.8,1.0},
  yticklabel={\pgfmathparse{\tick*100}\pgfmathprintnumber[fixed,precision=0]{\pgfmathresult}\%},
  xticklabel style={font=\scriptsize},
  yticklabel style={font=\scriptsize},
  axis lines=left,
  axis line style={draw=vsgGrey, line width=0.6pt},
  ymajorgrids, grid style={draw=vsgGrey!22, line width=0.4pt},
  clip=false,
  legend style={
    at={(0.5,1.02)}, anchor=south, legend columns=2,
    draw=none, fill=none, font=\scriptsize, column sep=14pt,
  },
]

\fill[vsgBad!9] (axis cs:0,0) rectangle (axis cs:0.04,1.0);
\draw[vsgBad!45, densely dotted, line width=0.5pt] (axis cs:0.04,0) -- (axis cs:0.04,1.0);

\addplot[draw=vsgGrey!85, mark=*, mark size=1.5pt, line width=1.1pt,
         mark options={fill=vsgGrey!85, draw=white, line width=0.3pt}]
  table[col sep=comma, x=flag_rate, y=precision]{data/figures/fig05_baseline_sweep.csv};
\addlegendentry{\texttt{vsix-audit}, alert threshold swept}

\addplot[draw=vsgBad, mark=*, mark size=1.7pt, line width=1.6pt, forget plot,
         mark options={fill=vsgBad, draw=white, line width=0.3pt},
         restrict x to domain=0:0.0900]
  table[col sep=comma, x=flag_rate, y=precision]{data/figures/fig05_baseline_sweep.csv};

\addplot[draw=vsgGood, mark=square*, mark size=3.4pt, line width=1.5pt, densely dashed,
         mark options={fill=vsgGood, draw=white, line width=0.5pt, solid}]
  table[col sep=comma, x=flag_rate, y=precision]{data/figures/fig05_vsguard_points.csv};
\addlegendentry{VSGuard operating points}

\node[anchor=south, align=center, text=vsgGood!70!black, inner sep=1.5pt]
  at (axis cs:0.0853,1.0) {\textsc{Strict}\\[-1pt]\textbf{98.4\%}};
\node[anchor=south, align=center, text=vsgGood!70!black, inner sep=1.5pt]
  at (axis cs:0.2079,0.975) {\textsc{Union}\\[-1pt]\textbf{95.8\%}};
\node[anchor=south, align=center, text=vsgGood!70!black, inner sep=1.5pt]
  at (axis cs:0.6163,0.865) {\textsc{Triage}\\[-1pt]\textbf{83.6\%}};

\draw[<->, >={Stealth[length=2.6pt]}, vsgBad, line width=1.1pt]
  (axis cs:0.0866,0.815) -- (axis cs:0.0866,0.955);
\draw[vsgBad, line width=0.6pt] (axis cs:0.0885,0.885) -- (axis cs:0.115,0.715);
\node[anchor=west, align=left, text=vsgBad, inner sep=2pt]
  at (axis cs:0.112,0.655)
  {\textbf{$+$19.65\,pp}\\[-1pt]\scriptsize 98.44\% vs.\ 78.79\%\\[-2pt]\scriptsize at matched flag rate};

\draw[-{Stealth[length=2.6pt]}, vsgBad, line width=0.7pt]
  (axis cs:0.075,0.36) to[bend right=18] (axis cs:0.0335,0.50);
\node[anchor=west, align=left, text=vsgBad, inner sep=1pt]
  at (axis cs:0.078,0.31)
  {\textbf{Precision collapses}\\[-1pt]\scriptsize to 0\% at $\ge$20 alerts};

\node[anchor=north, align=center, text=vsgGrey!90!black, inner sep=1pt]
  at (axis cs:0.46,0.745) {\scriptsize flat 82--85\% for thresholds 1--5\\[-2pt]\scriptsize (62.6\% $\rightarrow$ 30.9\% flagged)};

\end{axis}
\end{tikzpicture}

%% file: figures/pgf/fig06_roc_pr.tex
\begin{tikzpicture}[font=\footnotesize]

\begin{axis}[
  name=rocplot,
  width=0.405\linewidth, height=62mm,
  xlabel={False-positive rate (FPR)},
  ylabel={True-positive rate (recall)},
  xlabel style={font=\footnotesize, yshift=1pt},
  ylabel style={font=\footnotesize, yshift=-2pt},
  xmin=0, xmax=1.0, ymin=0, ymax=1.0,
  xtick={0,0.2,0.4,0.6,0.8,1.0}, ytick={0,0.2,0.4,0.6,0.8,1.0},
  xticklabel style={font=\scriptsize, /pgf/number format/.cd, fixed, precision=1, zerofill},
  yticklabel style={font=\scriptsize, /pgf/number format/.cd, fixed, precision=1, zerofill},
  axis lines=left,
  axis line style={draw=vsgGrey, line width=0.6pt},
  grid=both, minor tick num=0, grid style={draw=vsgGrey!20, line width=0.4pt},
  title={\textbf{(a) ROC curve}},
  title style={font=\footnotesize, yshift=-1pt},
  clip=false,
  legend cell align=left,
  legend columns=3,
  legend style={
    at={(1.13,1.20)}, anchor=south,
    draw=none, fill=none,
    font=\scriptsize, column sep=7pt, inner sep=1pt,
  },
]
\addplot[draw=vsgGrey!70, line width=0.6pt, densely dotted, forget plot] coordinates {(0,0) (1,1)};
\addplot[fill=vsgStatic!10, draw=none, forget plot]
  table[col sep=comma, x=a1_fpr, y=a1_tpr]{data/figures/fig06_roc_curve.csv} \closedcycle;
\addplot[draw=vsgStatic, line width=1.5pt]
  table[col sep=comma, x=a1_fpr, y=a1_tpr]{data/figures/fig06_roc_curve.csv};
\addlegendentry{Group-disjoint split}
\addplot[draw=vsgDynamic, line width=1.5pt, densely dashed]
  table[col sep=comma, x=a2_fpr, y=a2_tpr]{data/figures/fig06_roc_curve.csv};
\addlegendentry{Temporal split}
\addplot[only marks, mark=square*, mark size=3.2pt,
         mark options={fill=vsgGood, draw=white, line width=0.5pt}]
  table[col sep=comma, x=fpr, y=recall]{data/figures/fig05_vsguard_points.csv};
\addlegendentry{VSGuard operating points}
\node[anchor=west, font=\scriptsize, text=vsgGood!70!black, inner sep=1pt]
  at (axis cs:0.05,0.10) {\textsc{Strict}};
\node[anchor=west, font=\scriptsize, text=vsgGood!70!black, inner sep=1pt]
  at (axis cs:0.07,0.27) {\textsc{Union}};
\node[anchor=north west, font=\scriptsize, text=vsgGood!70!black, inner sep=1pt]
  at (axis cs:0.33,0.745) {\textsc{Triage}};
\node[anchor=south east, align=right, font=\scriptsize, inner sep=2pt]
  at (axis cs:0.98,0.04)
  {\textcolor{vsgStatic}{\textbf{AUC 0.80}}\\[-1pt]\textcolor{vsgDynamic}{\textbf{AUC 0.84}}};
\end{axis}

\begin{axis}[
  at={(rocplot.east)}, anchor=west, xshift=13mm,
  width=0.405\linewidth, height=62mm,
  xlabel={Recall},
  ylabel={Precision},
  xlabel style={font=\footnotesize, yshift=1pt},
  ylabel style={font=\footnotesize, yshift=-2pt},
  xmin=0, xmax=1.0, ymin=0.5, ymax=1.0,
  xtick={0,0.2,0.4,0.6,0.8,1.0}, ytick={0.5,0.6,0.7,0.8,0.9,1.0},
  xticklabel style={font=\scriptsize, /pgf/number format/.cd, fixed, precision=1, zerofill},
  yticklabel style={font=\scriptsize, /pgf/number format/.cd, fixed, precision=1, zerofill},
  axis lines=left,
  axis line style={draw=vsgGrey, line width=0.6pt},
  grid=both, minor tick num=0, grid style={draw=vsgGrey!20, line width=0.4pt},
  title={\textbf{(b) Precision--recall curve}},
  title style={font=\footnotesize, yshift=-1pt},
  clip=false,
]
\addplot[fill=vsgStatic!10, draw=none, forget plot]
  table[col sep=comma, x=a1_recall, y=a1_precision]{data/figures/fig06_pr_curve.csv} \closedcycle;
\addplot[draw=vsgStatic, line width=1.5pt, forget plot]
  table[col sep=comma, x=a1_recall, y=a1_precision]{data/figures/fig06_pr_curve.csv};
\addplot[draw=vsgDynamic, line width=1.5pt, densely dashed, forget plot]
  table[col sep=comma, x=a2_recall, y=a2_precision]{data/figures/fig06_pr_curve.csv};
\addplot[only marks, mark=square*, mark size=3.2pt, forget plot,
         mark options={fill=vsgGood, draw=white, line width=0.5pt}]
  table[col sep=comma, x=recall, y=precision]{data/figures/fig05_vsguard_points.csv};
\draw[vsgGood!70, line width=0.5pt] (axis cs:0.126,0.975) -- (axis cs:0.11,0.905);
\draw[vsgGood!70, line width=0.5pt] (axis cs:0.30,0.950) -- (axis cs:0.34,0.875);
\draw[vsgGood!70, line width=0.5pt] (axis cs:0.76,0.828) -- (axis cs:0.62,0.765);
\node[anchor=north, align=center, font=\scriptsize, text=vsgGood!70!black, inner sep=1pt]
  at (axis cs:0.11,0.905) {\textsc{Strict}\\[-1pt]\textbf{98.4\%}};
\node[anchor=north, align=center, font=\scriptsize, text=vsgGood!70!black, inner sep=1pt]
  at (axis cs:0.36,0.875) {\textsc{Union}\\[-1pt]\textbf{95.8\%}};
\node[anchor=north, align=center, font=\scriptsize, text=vsgGood!70!black, inner sep=1pt]
  at (axis cs:0.55,0.765) {\textsc{Triage}\\[-1pt]\textbf{83.6\%}};
\node[anchor=south west, align=left, font=\scriptsize, inner sep=2pt]
  at (axis cs:0.02,0.51)
  {\textcolor{vsgStatic}{\textbf{AUC 0.89}}\\[-1pt]\textcolor{vsgDynamic}{\textbf{AUC 0.87}}};
\end{axis}
\end{tikzpicture}